\let\arxivSavedBibliographystyle\bibliographystyle
\def\bibliographystyle#1{}
\documentclass[pdflatex,sn-mathphys-num]{sn-jnl}% Math and Physical Sciences Numbered Reference Style
\let\bibliographystyle\arxivSavedBibliographystyle
\usepackage{graphicx}%
\usepackage{multirow}%
\usepackage{amsmath,amssymb,amsfonts}%
\usepackage{amsthm}%
\usepackage{mathrsfs}%
\usepackage[title]{appendix}%
\usepackage{xcolor}%
\usepackage{textcomp}%
\usepackage{manyfoot}%
\usepackage{booktabs}%
\usepackage{makecell}
\usepackage{algorithm}%
\usepackage{algorithmicx}%
\usepackage{algpseudocode}%
\usepackage{listings}%
\usepackage{tabularx}
\usepackage{pdfpages}
\usepackage{graphicx} 
\usepackage{hyperref}
\usepackage{placeins} 
\usepackage{ulem}

\theoremstyle{thmstyleone}%
\theoremstyle{thmstyletwo}%

\theoremstyle{thmstylethree}%

\usepackage{xcolor}
\usepackage[most]{tcolorbox}

\definecolor{DarkGray}{RGB}{65,65,65}
\definecolor{MediumGray}{RGB}{120,120,120}
\definecolor{VeryLightGray}{RGB}{249,249,249}

\definecolor{PromptBlue}{RGB}{65,90,120}
\definecolor{PromptHeader}{RGB}{218,228,238}
\definecolor{PromptBackground}{RGB}{247,249,252}

\definecolor{ResponseGray}{RGB}{95,100,105}
\definecolor{ResponseBackground}{RGB}{250,250,250}

\newcounter{interaction}

\newtcolorbox{promptbox}[1][]{
    enhanced,
    breakable,
    colback=PromptBackground,
    colframe=PromptBlue,
    colbacktitle=PromptHeader,
    coltitle=PromptBlue,
    boxrule=0.8pt,
    arc=2mm,
    left=5mm,
    right=5mm,
    top=3mm,
    bottom=3mm,
    before skip=6pt,
    after skip=6pt,
    fonttitle=\bfseries\large,
    title={PROMPT \theinteraction},
    boxed title style={sharp corners},
    attach boxed title to top left={
        xshift=0mm,
        yshift=0mm
    },
    #1
}

\newtcolorbox{responsebox}[1][]{
    enhanced,
    breakable,
    colback=ResponseBackground,
    colframe=ResponseGray,
    colbacktitle=ResponseGray,
    coltitle=white,
    boxrule=0.6pt,
    arc=2mm,
    left=5mm,
    right=5mm,
    top=3mm,
    bottom=3mm,
    before skip=6pt,
    after skip=6pt,
    fonttitle=\bfseries\large,
    title={CHATGPT RESPONSE \theinteraction},
    boxed title style={sharp corners},
    attach boxed title to top left={
        xshift=0mm,
        yshift=0mm
    },
    #1
}

\begin{document}

\title[SPRINTing ahead: Practical guidance for readying public data for longitudinal analyses]{SPRINTing ahead: Practical guidance for readying public data for longitudinal analyses}


\author*[1]{\fnm{Sophia} \sur{Yazzourh}}
\email{sophia.yazzourh@mcgill.ca}

\author[2]{\fnm{Janie} \sur{Coulombe}}

\author[1]{\fnm{Erica E. M.} \sur{Moodie}}

\author[4]{\fnm{Dany} \sur{El-Riachi}}

\author[3]{\fnm{Fanxing} \sur{Du}}

\author[3]{\fnm{Tianze} \sur{Jiao}}

\affil*[1]{
  \orgdiv{Department of Epidemiology, Biostatistics and Occupational Health},
  \orgname{McGill University}
}

\affil[2]{
  \orgdiv{Department of Mathematics and Statistics},
  \orgname{Université de Montréal}
}

\affil[3]{
  \orgdiv{College of Pharmacy},
  \orgname{University of Florida}
}

\affil[4]{
  \orgdiv{Department of Mathematics},
  \orgname{Université de Sherbrooke}
}


\abstract{Publicly available clinical trial databases are valuable resources for developing and evaluating statistical methods for longitudinal data, as well as studying clinical and epidemiological questions beyond the original study objectives. However, preparing analysis-ready longitudinal datasets often requires extensive preprocessing, which is not always documented in reproducible workflows, limiting accessibility and reuse. We present a reproducible workflow for longitudinal data preparation, illustrated using the Systolic Blood Pressure Intervention Trial (SPRINT). Starting from the original BioLINCC release, the workflow integrates repeated clinical measurements, harmonizes antihypertensive medications, reconstructs patient and treatment histories, and addresses missing covariates through multiple imputation. The resulting dataset includes 7,704 participants across seven standardized visits during the first year after randomization. We also investigate large language model-assisted medication harmonization, achieving 97.0\% agreement with expert classifications among medication names classified by both approaches. To illustrate the dataset's utility, we use generalized estimating equations to examine associations between cumulative treatment exposure and systolic blood pressure, and Q-learning to explore individualized treatment recommendations under different regression approaches and clinical objectives. The detailed workflow and accompanying R code support reproducible analyses of SPRINT data while providing a transferable template for preparing other publicly available clinical trial datasets.}




\maketitle

%\textcolor{red}{Journal targeted : \href{https://link.springer.com/journal/12874}{BMC Medical Research Methodology} }

\section{Introduction}\label{sec1}

Longitudinal data collected in clinical and medical settings, particularly those arising from clinical trials, represent a valuable resource for statistical research, as well as for exploring secondary clinical or epidemiological questions. By providing repeated observations of patients over time, these data offer opportunities to investigate how clinical conditions evolve, how treatments are administered and modified, and how health outcomes change throughout follow-up. Unlike cross-sectional data, longitudinal observations capture the temporal dimension of patient care, allowing researchers to study both population-level patterns and individual trajectories. However, this structure also introduces methodological challenges, as repeated measurements within individuals are correlated, patient characteristics may change over time, and treatment exposures often depend on previous clinical information. These features have motivated the development of a broad range of statistical approaches addressing different research questions, while emphasizing the importance of accurately representing patients' evolving clinical histories \cite{diggle2002analysis,zeger1988models}.

The successful application of longitudinal methods relies on the availability of datasets that adequately capture the complexity of patient trajectories over time. Publicly available health databases have therefore become essential resources for methodological research in epidemiology and biostatistics. Several landmark datasets have played a particularly important role in the development and evaluation of modern longitudinal methods. For example, the Clinical Antipsychotic Trials of Intervention Effectiveness (CATIE) study enrolled approximately 1,500 patients with schizophrenia and followed treatment modifications across multiple study phases involving several antipsychotic medications \cite{CATIE}. The Sequenced Treatment Alternatives to Relieve Depression (STAR*D) trial followed more than 4,000 patients with major depressive disorder through up to four sequential treatment levels, each offering multiple treatment options for patients who did not respond adequately to previous therapies \cite{STARD}. Similarly, the Combining Medications to Enhance Depression Outcomes (CO-MED) trial collected longitudinal treatment and outcome information for more than 600 patients receiving alternative antidepressant treatment strategies \cite{COMED}. Beyond the clinical trial setting, the Medical Information Mart for Intensive Care (MIMIC) database contains longitudinal electronic health records from tens of thousands of critically ill patients, including repeated physiological measurements, interventions, medications, and clinical outcomes recorded throughout intensive care unit stays \cite{PhysioNet-mimiciii-1.4}. Together, these datasets have provided valuable resources for methodological research, including the development and illustration of statistical methods for longitudinal treatment decision-making \cite{chakraborty2013statistical,laber2014set,schulte2015q}.

Increasingly, many funding bodies including the U.S. National Institutes of Health\footnote{\url{https://grants.nih.gov/grants/guide/notice-files/NOT-OD-21-013.html}} and the Canadian Tri-Agencies\footnote{\url{https://science.gc.ca/site/science/en/interagency-research-funding/policies-and-guidelines/research-data-management/tri-agency-research-data-management-policy}} are requiring investigators to make certain publicly-funded research data accessible to other researchers. While such public data sources provide invaluable opportunities for additional research and illustration of new statistical methodologies, there is often a steep learning curve associated with readying the public-release files for analyses. Challenges can include the merging of multiple files and the cleaning of free-text files, which can often include variants (or even typographical errors) of specific medications or diagnoses.

%% SPRINT 
In this paper, we use SPRINT as a case study to illustrate the
challenges of preparing publicly available clinical trial data
for longitudinal research. The publicly available Systolic Blood Pressure Intervention Trial (SPRINT) data have already been used
to develop and illustrate statistical methodologies
\cite{coulombe2025constructingoptimaldynamicmonitoring,
yazzourh2026nearequivalentqlearningpoliciesdynamic}. Our primary objective is to provide a transparent and reproducible
pipeline for transforming the publicly available SPRINT database
into an analysis-ready longitudinal dataset that supports a broad
range of statistical analyses, with particular attention to the
detailed treatment histories and sequential decision points
required for a longitudinal analysis. We document the key decisions involved in reconstructing patient follow-up, harmonizing repeated measurements across visits, defining treatment histories, and handling missing data. As medication harmonization represents a particularly important step in this process, we also investigate the potential contribution of large language models (LLMs) by comparing an LLM-assisted medication harmonization workflow with an expert-curated approach. To illustrate the utility of the resulting dataset for different statistical objectives, we consider two complementary applications: generalized estimating equations (GEEs) to investigate associations between cumulative antihypertensive treatment exposure and systolic blood pressure, and Q-learning to explore individualized treatment recommendations under different modeling approaches and clinical objectives. Beyond the specific context of SPRINT, our goal is to provide practical guidance that may facilitate the preparation and reuse of other publicly available clinical trial databases for longitudinal methodological research. To promote transparency and reproducibility, all data preparation scripts, together with the code used to reproduce the analyses and results presented in this paper, are made publicly available through a GitHub repository\footnote{\url{https://github.com/sophiayazzourh/SPRINT4Biostats}}.

The remainder of the paper is organized as follows. Section~2 describes the preparation of the SPRINT data, including the reconstruction of longitudinal patient histories, treatment harmonization, and the handling of missing data. Particular attention is given to evaluating the potential of LLMs for medication harmonization through a comparison with an expert-guided procedure. Section~3 presents the characteristics of the resulting longitudinal dataset. Section~4 illustrates its use through two complementary statistical applications: GEE analyses to investigate associations between cumulative antihypertensive treatment exposure and systolic blood pressure, and Q-learning to explore how regression approaches and clinical objectives influence individualized treatment recommendations. Finally, Section~5 discusses the main contributions and limitations of the proposed workflow.

\section{Preparing SPRINT for longitudinal analyses}

\subsection{Overview of the SPRINT trial and publicly available data}

The SPRINT \citep{sprint2015randomized,SPRINT} was a multicenter randomized clinical trial designed to evaluate whether targeting a systolic blood pressure below 120 mmHg (intensive treatment) could reduce cardiovascular morbidity and mortality compared with the standard target of below 140 mmHg (standard treatment) among adults at elevated cardiovascular risk. A total of 9,361 participants were randomized to either the intensive-treatment or the standard-treatment strategy. The primary outcome was a composite of myocardial infarction, other acute coronary syndromes, stroke, heart failure, or death from cardiovascular causes.

Participants attended monthly visits during the first three months following randomization and quarterly visits thereafter. Demographic information was collected at baseline, while clinical measurements, laboratory assessments, medication records, adverse events, and clinical outcomes were recorded repeatedly throughout follow-up. In addition to the primary cardiovascular outcome, the publicly available database contains information on all-cause mortality, hospitalizations, kidney outcomes, and several safety outcomes including hypotension, syncope, electrolyte abnormalities, bradycardia, injurious falls, and acute kidney injury.

Treatment management was guided by blood pressure targets rather than predefined medication regimens. Consequently, antihypertensive therapies could be initiated, discontinued, or modified throughout follow-up in order to achieve the assigned blood pressure goal, resulting in detailed longitudinal records of medication use and treatment changes over time.

The SPRINT data are publicly available through the National Heart, Lung, and Blood Institute's BioLINCC repository.\footnote{\url{https://biolincc.nhlbi.nih.gov/studies/sprint/}} Access to the data requires completion of a data use agreement, after which investigators can download the complete collection of study datasets together with the study documentation and data dictionary.\footnote{\url{https://biolincc.nhlbi.nih.gov/media/studies/sprint/data_dictionary/SPRINT_2020b.pdf}} The data preparation workflow and accompanying R code were developed and validated using the SPRINT dataset last updated on December 18, 2025, ensuring compatibility with this specific version of the publicly available data.

The downloaded archive contains data from both the main SPRINT trial and several ancillary studies. Rather than being distributed as a single longitudinal dataset, the information is organized into approximately sixty separate data tables covering a wide range of study domains. The accompanying data dictionary provides detailed descriptions of all variables, coding schemes, and table structures. Each table is linked through a unique participant identifier (\texttt{MASKID}), allowing information collected across different study components and follow-up visits to be merged.

\subsection{Longitudinal data representation}

\begin{figure}
    \centering
    \includegraphics[width=1.0\linewidth]{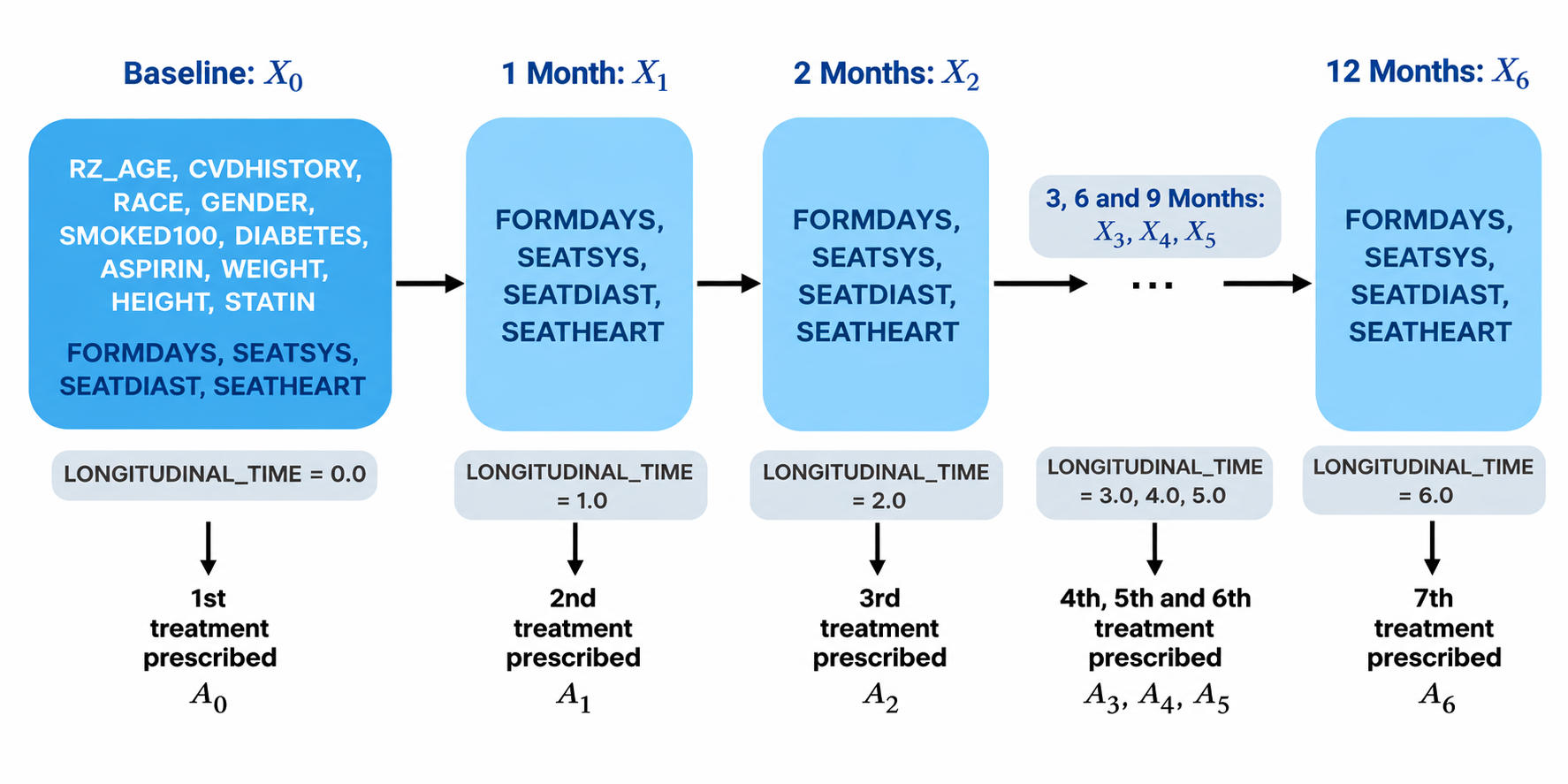}

    \caption{Longitudinal organization of the SPRINT data after preprocessing. Baseline characteristics ($X_0$) and repeated clinical measurements ($X_1,\ldots,X_6$) define seven observation times indexed by \texttt{LONGITUDINAL\_TIME}. Treatment regimens ($A_0,\ldots,A_6$) are recorded at the seven corresponding visits.}

    \label{fig:DRR_SPRINT}
\end{figure}

For each participant $i=1,\ldots,n$, we define the longitudinal patient history available at time $t$ as

\begin{equation}
H_{it} = (X_{i0}, A_{i0}, X_{i1}, A_{i1}, \ldots, A_{i,t-1}, X_{it}),
\qquad t=0,\ldots,T.
\end{equation}

\noindent where $X_{i0}$ denotes the baseline covariates measured at study entry, $X_{it}$ denotes the collection of covariates observed at follow-up time $t$, and $A_{it}$ denotes the treatment regimen prescribed at visit $t$, for $t=0,\ldots,T$. In the SPRINT application, we restricted the longitudinal analysis to the first year following randomization, as extending follow-up beyond this period would introduce substantial additional missingness and complicate the reconstruction of complete patient trajectories. Within this observation window, the longitudinal representation encompasses seven observation times ($t=0,\ldots,6$) and seven treatment records, as illustrated in Figure~\ref{fig:DRR_SPRINT}.

To conform to this longitudinal structure, we first identified the baseline covariates defining the initial patient state $X_0$. These consisted of \texttt{RZ\_AGE} (age at randomization), \texttt{GENDER} (sex), \texttt{RACE} (self-reported race), \texttt{CVDHISTORY} (history of cardiovascular disease), \texttt{SMOKED100} (smoking history), \texttt{DIABETES} (diabetes status), \texttt{ASPIRIN} (aspirin use), \texttt{STATINE} (statin use), \texttt{WEIGHT}, and \texttt{HEIGHT}. These variables were measured once at baseline and remained fixed throughout follow-up. They were extracted from multiple SPRINT data tables, and a complete description of each variable, together with its source table, is provided in Appendix~\ref{tab:baseline_covariates_annexe}

We then selected a subset of the time-varying covariates available
in SPRINT to construct the longitudinal patient histories used in
our analyses. These included repeated measurements of seated systolic blood
pressure (\texttt{SEATSYS}), seated diastolic blood pressure
(\texttt{SEATDIAST}), seated heart rate (\texttt{SEATHEART}),
and the number of days since randomization (\texttt{FORMDAYS}).
A complete description of these variables and their corresponding
source tables is provided in Appendix~\ref{tab:time_varying_covariates}.

Patient follow-up was reconstructed using three temporal variables from the original SPRINT database. The first, \texttt{VISITCODE}, identifies the study visit (\texttt{RZ1}, \texttt{RZ2}, \texttt{1M}, \texttt{2M}, \texttt{3M}, \texttt{6M}, \texttt{9M}, and \texttt{12M}). The second, \texttt{VISITORDER}, specifies the chronological order of these visits, taking values from 1 to 8, respectively. The third, \texttt{FORMDAYS}, records the number of days elapsed since randomization. An important distinction arises at baseline, where the original SPRINT database identifies two separate visits: \texttt{RZ1}, corresponding to \texttt{VISITORDER} = 1, and \texttt{RZ2}, corresponding to \texttt{VISITORDER} = 2. These two visits contain complementary information required to construct the initial patient history. Specifically, baseline covariates ($X_{i0}$) are associated with \texttt{RZ1}, whereas the initial treatment ($A_{i0}$) is recorded at \texttt{RZ2}. To align these original visit records with the longitudinal structure defined above, we introduced a new temporal variable, \texttt{LONGITUDINAL\_TIME}, indexing seven observation times from $t=0$ to $t=6$. This was achieved by combining the information from \texttt{RZ1} and \texttt{RZ2} into a single baseline observation at $t=0$, containing both $X_{i0}$ and $A_{i0}$, and assigning $t=1,\ldots,6$ to the six subsequent follow-up visits scheduled at 1, 2, 3, 6, 9, and 12 months after randomization.

This longitudinal representation includes seven observation times and seven corresponding treatment records. However, only six treatment decision stages are considered in the subsequent analyses, as each prescribed treatment is associated with the following observation interval. Consequently, the treatment recorded at 12 months ($A_{i6}$) is retained in the dataset but excluded from the analyses, since no subsequent clinical outcome ($X_{i7}$) is observed within the first-year observation window.

\subsection{Treatment data processing and harmonization}

To facilitate the interpretation of the medication harmonization
and treatment representation procedures described below,
Appendix~\ref{app:treatment_terminology} provides an overview
of the terminology and pharmacological classification systems
used throughout this study.

\subsubsection{Expert-guided treatment harmonization}

In SPRINT, antihypertensive treatment regimens were reviewed and adjusted during study visits according to the assigned blood pressure target. Medication records documented the prescribed regimens, including medications continued, initiated, or discontinued at each visit. These regimens were intended to be followed during the subsequent interval, consistent with the longitudinal representation described in Section~2.2. The original medication records contained 2,309 distinct raw medication names. Across multiple treatment decision points, these records yielded 4,010 distinct observed treatment regimens, motivating the need for a reduced treatment representation suitable for longitudinal analyses.

To standardize these records, we followed the two-step medication harmonization and classification procedure established by \citeauthor{coulombe2025constructingoptimaldynamicmonitoring}~(\citeyear{coulombe2025constructingoptimaldynamicmonitoring}). The first step consisted of cleaning and harmonizing raw medication names to identify and standardize their active ingredients, including the correction of spelling inconsistencies, resolution of abbreviations and synonymous names, and identification of the active ingredients in combination products. Limited assistance from ChatGPT (GPT-5, OpenAI; August 2026) was used to facilitate some of these cleaning tasks, with all resulting decisions reviewed and verified. The second step consisted of assigning the standardized active ingredients to the 11 pharmacological classes defined by the experts: angiotensin-converting enzyme inhibitors (ACEi), angiotensin receptor blockers (ARB), calcium channel blockers (CCB), beta blockers, thiazide diuretics, loop diuretics, potassium-sparing diuretics, alpha blockers, centrally acting antihypertensive agents, vasodilators, and direct renin inhibitors. Each observed treatment regimen was then represented by its corresponding combination of pharmacological classes, yielding 477 distinct class-based treatment regimens compared with the original 4,010, an 88.1\% reduction.

\subsubsection{LLM-based treatment harmonization}
\label{Llmvsdoc}

As an alternative to the expert-guided procedure, we investigated whether an LLM could independently develop a medication harmonization and classification procedure without access to expert-derived rules or mappings. The objective was not to reproduce the expert classifications through iterative refinement, but to evaluate the classifications obtained from an independently generated procedure against the expert-based reference. We used ChatGPT (OpenAI; GPT-5.6 Sol), given its widespread 
use among generative AI systems \cite{liu2026earth}.

The input provided to the LLM consisted exclusively of the 2,309
distinct raw medication names, prior to any cleaning or
harmonization. These were provided as a decontextualized list, without information linking medications to individual participants, visits, or treatment trajectories. The interaction was conducted in a private browsing session on a computer that had not previously been used for AI-related, statistical, or biostatistical queries, to minimize the potential influence of prior browsing activity or personalized context. The prompts were intentionally kept minimally directive. ChatGPT was asked to propose a reproducible strategy for cleaning the medication-name variable for statistical analysis and subsequently to apply this strategy and generate the corresponding R code. The prompts and generated responses are presented in Appendix~\ref{app:llm_prompts}, and the generated R script is available in the accompanying GitHub repository. The reproduced interactions end when the script was first tested. Subsequent exchanges concerned only the correction of programming errors preventing execution and did not involve changes to the proposed medication harmonization or classification procedure.

The LLM proposed a procedure to standardize raw medication names by resolving spelling and formatting variations, generic and brand names, formulations, and combination products. It also independently introduced a pharmacological classification system. The generated R script implemented this procedure through text normalization, explicit dictionaries, and rule-based correspondences. Original medication names were preserved, while medication instructions were removed during normalization. For each raw medication name, the script produced a standardized medication name, a pharmacological classification, a classification status, and the rule used to obtain the result. Names that could not be classified were retained as \texttt{UNMAPPED}, without manual correction.

The expert-guided and LLM-generated procedures produced different pharmacological classification systems, detailed in Appendix~\ref{app:treatment_terminology} (Table~\ref{tab:treatment_classification}). The expert-guided procedure defined 29 classification categories based on 11 pharmacological classes, whereas the LLM independently defined 33 labels, of which 32 were observed in the SPRINT medication records. To enable comparison between the two procedures, we established a correspondence between their classification systems (Table~\ref{tab:classification_crosswalk}). Among the 32 observed LLM labels, 22 could be mapped to 17 distinct expert-defined categories, including one exact label match and 21 labels requiring terminology harmonization. The remaining 10 labels had no equivalent in the expert nomenclature. This correspondence aligned the classification systems without modifying the original classifications assigned by either procedure. 

We evaluated the two workflows in terms of classification coverage and agreement, using the 2,309 distinct raw medication names as the unit of comparison. Classification coverage was defined as the proportion of raw medication names assigned a pharmacological classification by each workflow. The expert-guided workflow classified 2,106 names (91.2\%), compared with 1,953 (84.6\%) for the LLM-generated workflow. Of the names classified by the LLM, 1,897 could be mapped to the expert nomenclature, corresponding to 82.2\% of all raw medication names. Agreement was evaluated among the 1,840 names (79.7\%) classified by both workflows under the expert nomenclature. Of these, 1,784 received identical pharmacological classifications (97.0\% agreement), whereas 56 (3.0\%) received discordant classifications. Most discordances involved combination products for which the LLM-generated workflow omitted one or more pharmacological classes. The two most frequent patterns were \texttt{ACEi + Thiazide} classified as \texttt{ACEi} ($n=16$) and \texttt{PotassiumSparing + Thiazide} classified as \texttt{PotassiumSparing} ($n=14$). Together, these accounted for 53.6\% of discordances, while the four most frequent patterns accounted for 69.6\%. The workflows also differed in classification coverage: among the 2,106 names classified by the expert-guided workflow, 266 remained \texttt{UNMAPPED} by the LLM-generated workflow, all of which had required medication-name harmonization in the expert-guided procedure. Conversely, the LLM classified 57 names that remained unclassified by the expert-guided workflow.

The LLM-generated workflow required less than five hours of human involvement, including interactions with ChatGPT, code verification, and adjustments necessary for execution. Once implemented, both the LLM-generated and expert-based R scripts had similar execution times of a few minutes.

\subsection{Handling missing data}

Before addressing missing covariate and clinical measurement values,
we assessed missingness among all 9,361 randomized participants, prior
to cohort selection and multiple imputation. This assessment covered
baseline covariates, repeated clinical measurements, and treatment
information across the seven scheduled visits, including absent visit
records. Detailed information on missingness is provided in
Table~\ref{tab:missing_data_appendix} in the Appendix. We then
restricted the analytic cohort to participants with complete visit
records over the first year of follow-up. Participants were excluded
if at least one of the seven scheduled visits was missing or if
treatment information was unavailable at any of the six treatment
decision stages (baseline through 9 months). The treatment recorded
at 12 months was retained in the dataset but was not required to be
observed, as this visit was not considered a treatment decision stage.
Missing treatment assignments were not imputed because of the
complexity of reconstructing treatment regimens involving multiple
pharmacological classes. The resulting analytic cohort comprised
7,704 participants.

Missing baseline covariate and longitudinal clinical measurement
values were subsequently handled using multiple imputation by chained
equations (MICE) \cite{van2011mice}. Imputation was performed in long
format, with each row corresponding to a participant at a scheduled
visit. Predictive mean matching was used for continuous variables,
including height, weight, HDL cholesterol, systolic blood pressure,
diastolic blood pressure, and heart rate. Multinomial logistic
regression was used for race and smoking history (SMOKED100, retained
in its four-category encoding), while binary logistic regression was
used for statin use, aspirin use, and diabetes. The imputation models
incorporated the available baseline and longitudinal variables as
potential predictors, including demographic and clinical
characteristics, treatment assignments, and follow-up time. The
predictor matrix was initialized using the default MICE specification,
with participant identifiers and visit codes excluded as predictors.
Treatment assignments, visit timing, and participant identifiers were
not imputed. Five imputed datasets were generated, each using 20
iterations of the chained equations algorithm. A fixed random seed
was used to ensure reproducibility.

The missing-data procedure presented here corresponds to the choices
made for our illustrative analyses. The accompanying R scripts allow
users to modify the imputation models according to their research
question and subsequent analysis model, including the selection of
predictors, imputation methods, and number of imputed datasets.

\section{Characteristics of the resulting longitudinal dataset}

The preprocessing pipeline described in the previous section yielded a harmonized longitudinal dataset comprising 7,704 participants, suitable for subsequent statistical analyses. The dataset is organized in long format, with one observation per participant at each of the seven scheduled visits (baseline, 1, 2, 3, 6, 9, and 12 months). It includes baseline characteristics, repeated clinical measurements, and treatment regimens recorded at each visit.

\begin{table}[ht]
\centering
\caption{Baseline characteristics of the analytic cohort ($N = 7,\!704$). Continuous variables are presented as mean (SD) and categorical variables as $n$ (\%). HDL: high-density lipoprotein; SD: standard deviation; bpm: beats per minute.}
\label{tab:baseline_characteristics}
\begin{tabular}{lc}
\toprule
Characteristic & Value \\
\midrule
Age, years & 68.0 (9.3) \\
Female, $n$ (\%) & 5,035 (65.4) \\
HDL cholesterol, mg/dL & 51.3 (16.5) \\
Systolic blood pressure, mmHg & 139.6 (15.5) \\
Diastolic blood pressure, mmHg & 78.0 (11.9) \\
Heart rate, bpm & 65.9 (11.4) \\
History of cardiovascular disease, $n$ (\%) & 1,555 (20.2) \\
Diabetes, $n$ (\%) & 125 (1.6) \\
Smoking history, $n$ (\%) & 4,268 (55.4) \\
Aspirin use, $n$ (\%) & 4,015 (52.1) \\
Statin use, $n$ (\%) & 2,416 (31.4) \\
\addlinespace
Race, $n$ (\%) & \\
\hspace{3mm}White & 5,169 (67.1) \\
\hspace{3mm}Black & 2,291 (29.7) \\
\hspace{3mm}Asian & 63 (0.8) \\
\hspace{3mm}Other & 182 (2.4) \\
\bottomrule
\end{tabular}
\end{table}

Table~\ref{tab:baseline_characteristics} summarizes the baseline characteristics of the final analytic cohort ($N = 7,\!704$). Participants had a mean age of 68.0 years (SD 9.3), and 65.4\% were female. Baseline systolic and diastolic blood pressures averaged 139.6 mmHg (SD 15.5) and 78.0 mmHg (SD 11.9), respectively, with a mean HDL cholesterol level of 51.3 mg/dL (SD 16.5). Approximately one-fifth of participants had a history of cardiovascular disease, over half reported a smoking history or were receiving aspirin therapy, and nearly one-third were receiving statin therapy.

\begin{figure}
    \centering
    \includegraphics[width=0.85\linewidth]{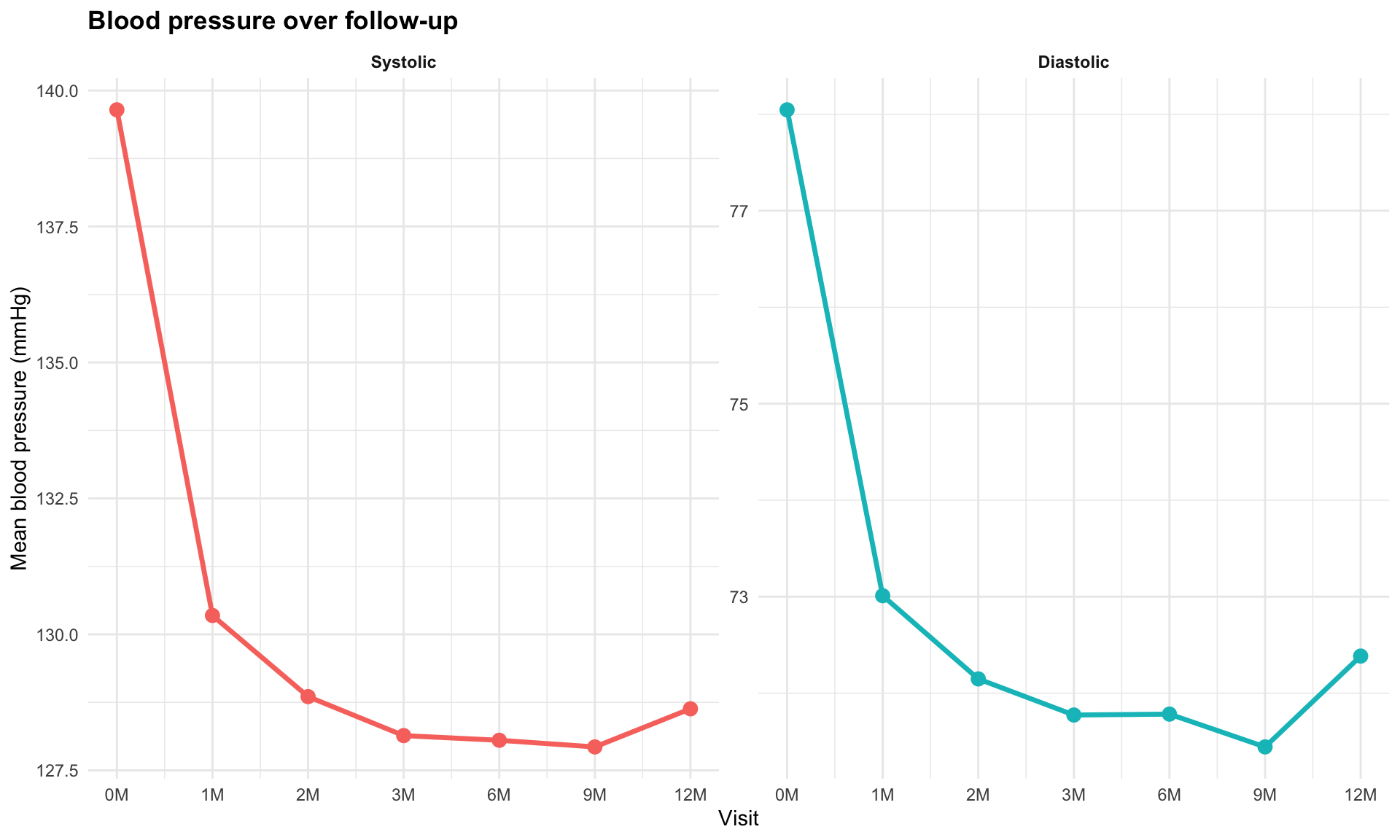}
    \caption{Mean systolic (left) and diastolic (right) blood pressure across the seven standardized follow-up visits of the reconstructed SPRINT longitudinal dataset. The figure illustrates the temporal evolution of blood pressure during the first year following randomization.}
    \label{fig:longitudinal_measurements}
\end{figure}

Figure~\ref{fig:longitudinal_measurements} illustrates the evolution of mean systolic and diastolic blood pressure over the first year of follow-up. Both measures decreased markedly during the first months after randomization, reflecting the initiation and intensification of antihypertensive treatment, before reaching a relatively stable plateau for the remainder of follow-up. This temporal pattern is consistent with the clinical objectives of the SPRINT trial and illustrates the ability of the reconstructed dataset to capture meaningful longitudinal changes in patients' clinical status.

\section{Illustrative analyses: regression methods for longitudinal data}
\label{sec_illustration}

In this section, we provide two illustrations of analyses leveraging the longitudinal nature of the SPRINT dataset. The first focuses on a more classical approach to correlated data, implementing a GEE to explore the association between cumulative measures of antihypertensive medications, whereas the second focuses on a Dynamic Treatment Regime (DTR) analysis of specific antihypertensives using Q-learning.

\subsection{GEE: cumulative treatment associations}

Longitudinal data arise frequently in clinical research, where repeated measurements are collected from the same individuals over time to investigate changes in health outcomes and their associations with patient characteristics or treatment exposures. Because observations from the same individual are generally correlated, statistical methods for longitudinal data must account for within-subject dependence. Generalized estimating equations (GEEs), introduced by \cite{liang1986longitudinal}, provide a regression-based framework for analyzing correlated outcomes and estimating population-averaged associations between covariates and a response variable. Extending generalized linear models to longitudinal and clustered data, GEEs specify a model for the marginal mean of the outcome while accounting for within-subject correlation through a working correlation matrix. Common working correlation structures include independence, exchangeable correlation, which assumes a constant correlation between repeated measurements, and first-order autoregressive correlation, AR(1), which assumes that correlation decreases with increasing separation between measurement occasions. Model parameters are estimated by solving a system of estimating equations, and robust sandwich variance estimators can be used to obtain standard errors that remain asymptotically valid under misspecification of the working correlation structure, subject to standard regularity conditions. Unlike subject-specific approaches, such as generalized linear mixed models, GEEs focus on average associations at the population level rather than individual trajectories. For further methodological details on GEEs and their application to longitudinal data analysis, we refer readers to \cite{zeger1986longitudinal,hardin2002generalized}.

In this application, we investigate the association between SBP and two cumulative measures of antihypertensive treatment exposure using GEEs. Specifically, we examine how a one-unit increase in each exposure is associated with SBP at the population level within groups of individuals who are of a common demographic and medical history, while accounting for the correlation between repeated measurements within individuals. We consider two definitions of cumulative treatment exposure and their association with SBP. Because the effect of exposure is not acute (i.e., a treatment switch at time $t$ should not impact the SBP at time $t$ but could impact future SBP), we only cumulate the exposure up until the previous visit, e.g., we look at the association of the exposure cumulated up to time $t-1$ on SBP measured at time $t$. The first exposure represents the cumulative number of antihypertensive regimen changes observed during follow-up up to the previous visit, where a change is defined at each visit as any modification relative to the previous visit, including treatment addition, withdrawal, or switching. All patients have an initial exposure value of zero, which increases by one whenever their treatment regimen differs from that recorded at the preceding visit. The second exposure, at visit $t$, represents the cumulative number of distinct antihypertensive drug classes prescribed up to the previous visit (time $t-1$). This measure increases only when a patient receives a drug class that has not been prescribed previously, thereby capturing the diversity of antihypertensive treatments received over time. For each exposure, we fit a separate GEE model with SBP as the outcome, both linear and quadratic terms for the exposure, and adjusting for age, gender, HDL cholesterol, cardiovascular disease history, race, and smoking history. The addition of a quadratic term for the exposure is motivated by the SBP temporal trends observed in Figure \ref{fig:longitudinal_measurements}. The statistical significance of the quadratic term is assessed and the corresponding p-value is presented for both exposures. Three working correlation structures are considered: independence, exchangeable, and first-order autoregressive (AR(1)). The independence structure assumes no correlation between repeated measurements, the exchangeable structure assumes a constant within-individual correlation, and the AR(1) structure assumes that correlation decreases geometrically with increasing separation between measurement occasions; empirical standard errors are used to capture the residual correlation that may not be adequately captured by the working correlation structure.

\begin{figure}[ht]
\centering
\includegraphics[width=\textwidth]{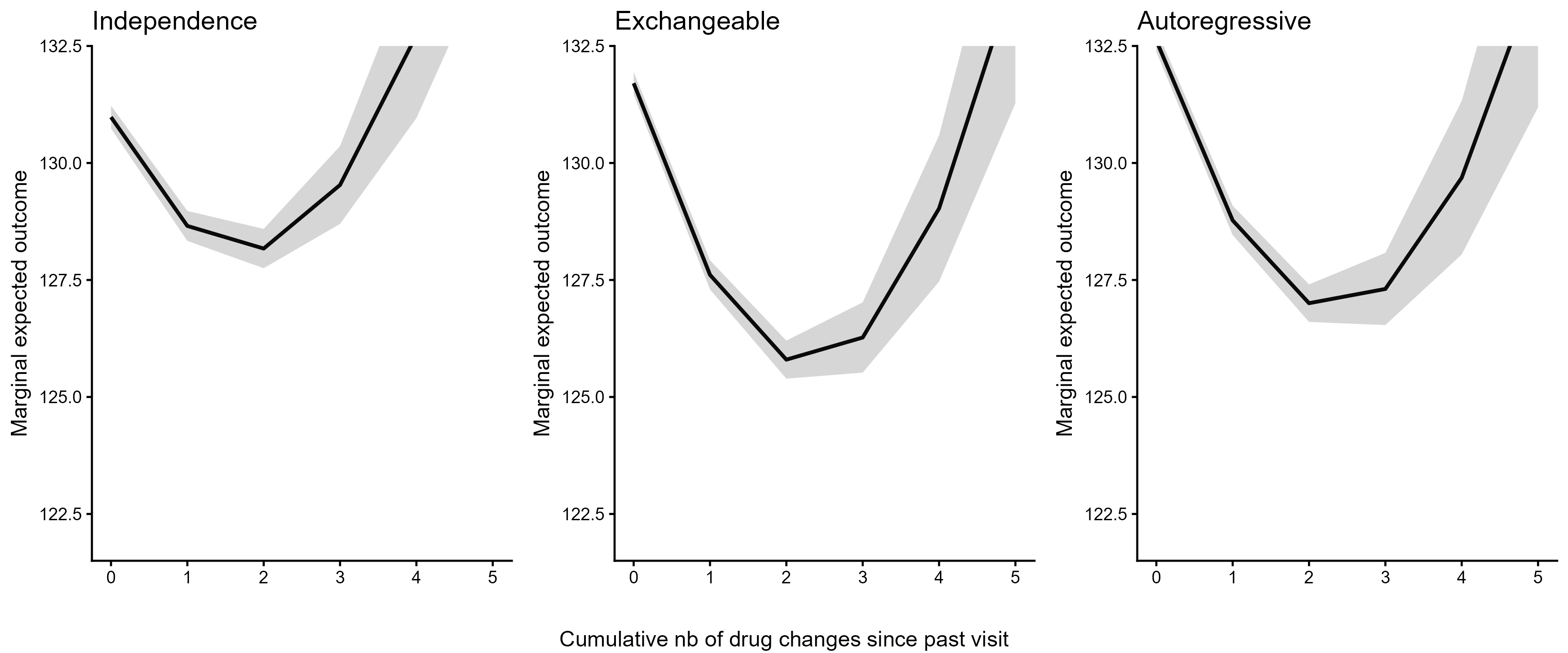}
\caption{Estimated marginal SBP according to
the cumulative number of antihypertensive treatment changes,
under three GEE working correlation structures.
Shaded areas represent 95\% confidence intervals.}
\label{fig:gee_switches}
\end{figure}

\begin{figure}[ht]
\centering
\includegraphics[width=\textwidth]{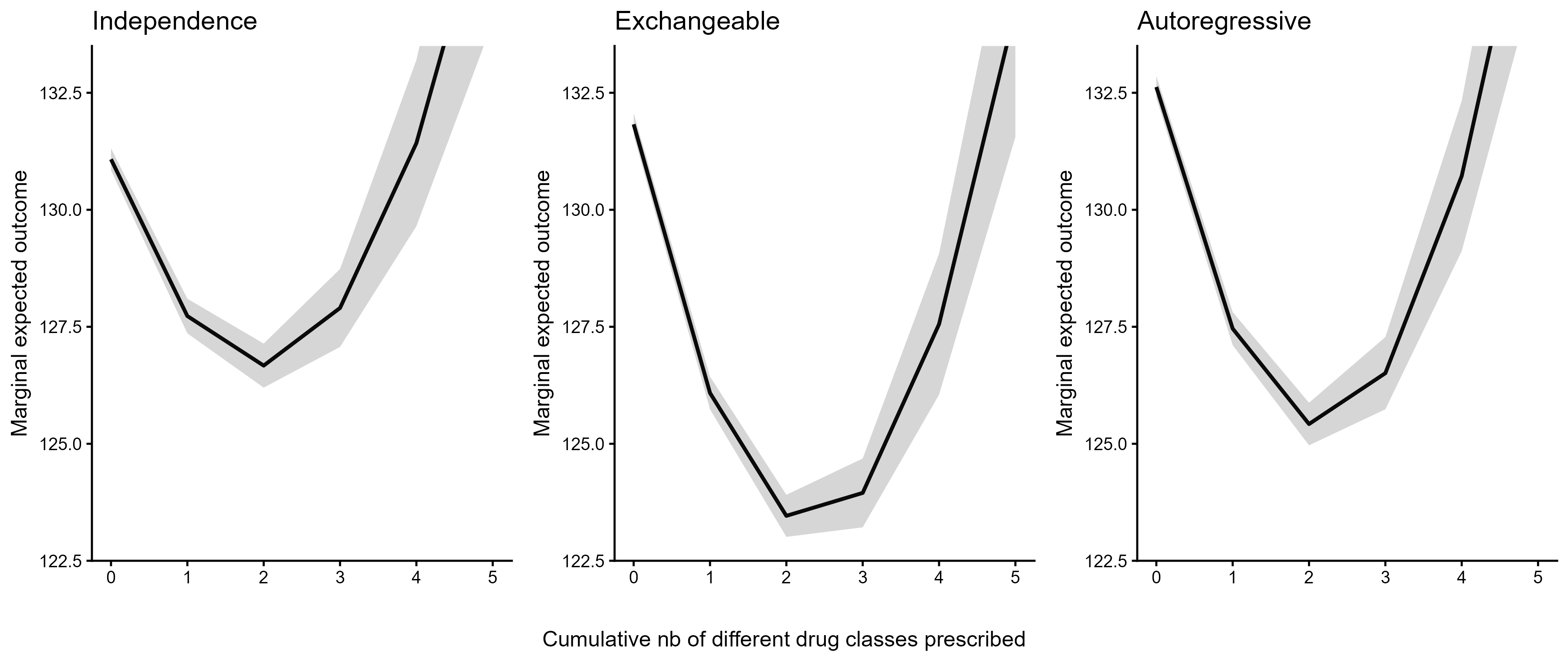}
\caption{Estimated marginal SBP according to
the cumulative number of distinct antihypertensive drug classes,
under three GEE working correlation structures.
Shaded areas represent 95\% confidence intervals.}
\label{fig:gee_classes}
\end{figure}

Figures~\ref{fig:gee_switches} and~\ref{fig:gee_classes} present the estimated SBP across cumulative treatment exposure levels under the three working correlation structures, with the remaining covariates fixed at their mean values. Table~\ref{tab:gee_results} reports the corresponding adjusted regression coefficients and 95\% confidence intervals. For both exposure definitions, the coefficients change across the correlation specifications but the directions of the coefficients remain the same (negative for linear terms, and positive for quadratic terms). P-values for the quadratic term were smaller than 0.001 in all six models. In Figures~\ref{fig:gee_switches} and~\ref{fig:gee_classes}, we find that the addition of a quadratic term allows for a U-shape relationship between mean SBP and the cumulative exposures. This U-shaped relationship suggests that mean SBP initially
decreases with increasing cumulative treatment exposure,
reaching a minimum at relatively low, non-zero exposure
levels, before increasing at higher exposure levels.
Importantly, neither exposure necessarily reflects
treatment intensification, as changes in antihypertensive regimens
may be driven by inadequate blood pressure control, adverse effects,
or patient preferences. The observed increase in mean SBP at higher
levels of cumulative exposure may therefore partly reflect
confounding by indication, rather than an adverse effect of
cumulative treatment exposure itself.

In Table~\ref{tab:gee_results} we further present a column with the exposure one-unit increase association with the mean SBP, which can be computed by taking the partial derivative of the linear predictor in the GEE model with respect to the cumulative exposure. It can be interpreted as follows: For a cumulative number of treatment changes of 2, a one-unit increase in that number is associated with a (-3.24 + 1.84 * 2) = 0.44 mmHg increase in mean BP under the independence structure, keeping everything else in the model constant. In this particular example, it is likely that the cross-sectional model does not equal the full conditional mean model, and so the independence working correlation is preferred \cite{sullivan1994cautionary}.

\begin{table}[ht]
\centering
\caption{Adjusted associations between cumulative antihypertensive
treatment exposures and SBP under different
GEE working correlation structures. }
\label{tab:gee_results}
\begin{tabular}{llccc}
\toprule
\textbf{Cumulative  } & \textbf{Correlation} &
\textbf{Linear term } &\textbf{Quadratic term  } & \textbf{One-unit}    \\
\textbf{  exposure} & \textbf{ } &
\textbf{  (95\% CI)} &\textbf{  (95\% CI)} &  \textbf{increase association}$^1$  \\ 
\midrule
Treatment changes
 & Independence & -3.24 (-3.78, -2.71)  & 0.92 (0.71, 1.13)  & -3.24 + 1.84 * exposure\\
 & Exchangeable & -5.24 (-5.72, -4.75) & 1.14 (0.95, 1.33) & -5.24 + 2.28 * exposure\\
 & AR(1)        & -4.88 (-5.38, -4.38) &  1.04 (0.84, 1.23) & -4.88 + 2.08 * exposure \\
\midrule
Distinct drug classes
 & Independence &  -4.50 (-5.08, -3.91) & 1.14 (0.92, 1.37) & -4.50 + 2.28 * exposure\\
 & Exchangeable & -7.30 (-7.82, -6.78)  & 1.56 (1.37, 1.75) & -7.30 + 3.12 * exposure\\
 & AR(1)        & -6.73 (-7.27, -6.19)  & 1.56 (1.36, 1.77) &  -6.73 + 3.12 * exposure\\
\bottomrule
\end{tabular}

1. Represents the association between a one-unit increase in the exposure and the mean SBP outcome when everything else is held constant; it corresponds to the partial derivative of the SBP model linear predictor with respect to the exposure and is a function of the exposure at which the association is evaluated. 
\end{table}

\subsection{Q-learning: personalization and predictive Performance}

Among the many applications of longitudinal data, precision medicine has emerged as an important area of research, aiming to tailor therapeutic strategies to individual patient characteristics \cite{kosorok2019precision}. We provide a second illustration using the SPRINT dataset in this context, focusing on the estimation of individualized antihypertensive treatment strategies. As patients may respond differently to the same treatment, with responses evolving over time, individualized strategies need to account for both current clinical information and previous treatment experiences. In this context, Dynamic Treatment Regimes (DTRs) provide a framework for formalizing individualized sequential treatment strategies, defining decision rules that map a patient's accumulated clinical history to a treatment recommendation at each decision point, with the objective of optimizing clinical outcomes \cite{chakraborty2013statistical,kosorok2015adaptive,kosorok2019precision}. To estimate DTRs, Q-learning is a regression-based approach that seeks to identify treatment strategies maximizing the expected cumulative reward, where rewards quantify the desirability of clinical outcomes associated with treatment decisions. The algorithm proceeds through backward recursion, starting from the final decision stage and moving toward the initial stage. At each stage, a regression model is used to estimate the Q-function, representing the expected cumulative reward conditional on the patient's available clinical history and treatment choice, assuming optimal treatment decisions at subsequent stages. The optimal treatment policy is then obtained by maximizing the estimated Q-function over the available treatment options at each decision stage, thereby identifying the treatment that maximizes the expected cumulative reward for each patient. For further details on Q-learning and reinforcement learning approaches to precision medicine, we refer readers to \cite{clifton2020q} and \cite{yazzourh2025medical}, respectively.

We applied Q-learning to the SPRINT longitudinal dataset, comprising 7,704 patients observed at seven scheduled visits. The longitudinal data were structured into six treatment decision stages ($t=0,\ldots,5$), with treatments prescribed at each visit associated with outcomes measured at the subsequent visit. The final visit ($t=6$) was therefore used for outcome assessment but not considered a decision stage, since the response to the treatment prescribed at this visit was not observed.
Three regression approaches were considered for estimating the
Q-functions: ordinary least squares (OLS), linear support vector
regression (SVR), and Random Forest (RF). To investigate how the choice of clinical objective influences
treatment recommendations, we considered four intermediate reward
functions based on SBP. Denoting by $S_t$
the SBP measured at stage $t$, these rewards are summarized in
Table~\ref{tab:reward_functions}.
The backward Q-learning algorithm used to incorporate these intermediate rewards into the estimation of the Q-functions is detailed in Appendix~\ref{app:qlearning_results} (Algorithm~\ref{alg:BQ}).

\begin{table}[htbp]
\centering
\caption{Reward functions considered in the Q-learning analysis.}
\label{tab:reward_functions}
\begin{tabular}{lll}
\toprule
Reward specification & Definition ($t=1,\ldots,6$) & Clinical objective \\
\midrule
SBP reduction
& $R_t^{(1)} = S_{t-1}-S_t$
& Maximize SBP reduction \\

Negative SBP
& $R_t^{(2)} = -S_t$
& Favor lower SBP values \\

SBP target of 120 mmHg
& $R_t^{(3)} = -|S_t-120|$
& Minimize deviation from 120 mmHg \\

SBP target of 130 mmHg
& $R_t^{(4)} = -|S_t-130|$
& Minimize deviation from 130 mmHg \\
\bottomrule
\end{tabular}

\vspace{2mm}
\begin{minipage}{0.95\textwidth}
\footnotesize
\textit{Note:} For all four reward specifications,
$R_0^{(k)}=0$, $k=1,\ldots,4$.
\end{minipage}
\end{table}

The reward specifications reflect different clinical objectives,
ranging from maximizing SBP reduction to maintaining SBP near
predefined targets. We applied Q-learning using three regression
approaches and four reward specifications. First, we assessed the heterogeneity of predicted treatment
regimens by examining the number of distinct regimens recommended
across patients at each decision stage and their pharmacological
class composition. Second, we compared the predictive performance of the three
regression approaches using SBP reduction as the reward.
Five-fold cross-validation was performed at the final decision
stage (month 9), evaluating predictions of SBP reduction
between months 9 and 12 using the root mean squared error
(RMSE), mean absolute error (MAE), and mean prediction error
(observed minus predicted SBP reduction).

\begin{figure}[htbp]
    \centering
    \includegraphics[
        width=\textwidth,
        height=0.85\textheight,
        keepaspectratio
    ]{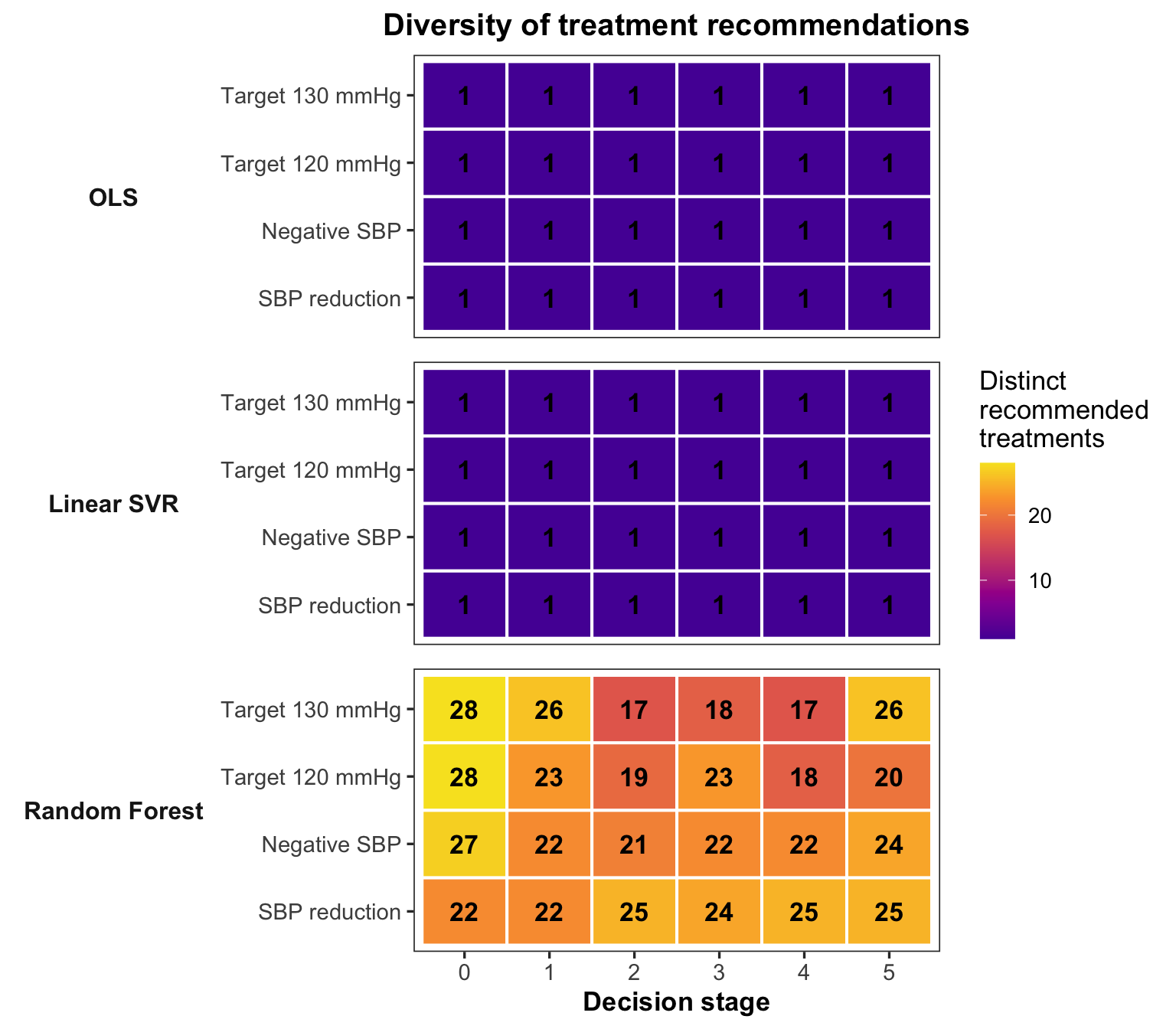}
    \caption{Number of distinct treatment regimens
    recommended across patients at each decision stage
    under four reward specifications, using ordinary
    least squares (OLS), linear support vector regression
    (SVR), and Random Forest (RF) for Q-function estimation.
    Each cell reports the number of unique recommended
    treatment regimens for the corresponding combination
    of regression approach, reward specification, and
    decision stage.}
    \label{fig:treatment_diversity}
\end{figure}

\begin{figure}[htbp]
    \centering
    \includegraphics[
        width=0.85\textwidth,
        height=0.85\textheight,
        keepaspectratio
    ]{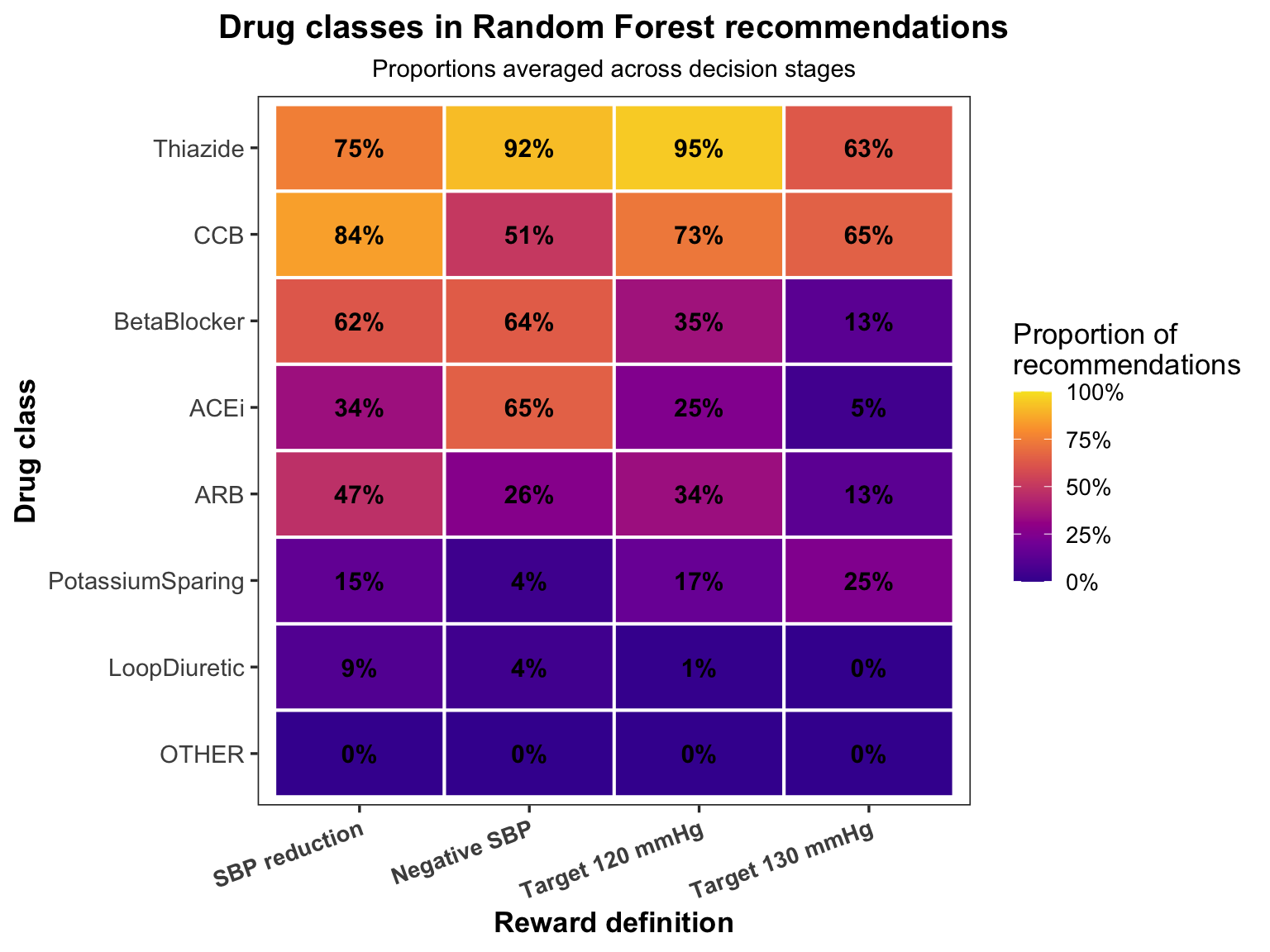}
    \caption{Pharmacological classes included in
    treatment regimens recommended by RF Q-learning
    under four reward specifications. Each percentage represents the average, across the six decision
    stages, of the proportion of patients whose recommended treatment
    regimen includes the corresponding pharmacological class. Stages at
    which a class was absent contribute a proportion
    of zero to the average. Because recommended
    regimens may contain multiple drug classes,
    percentages do not sum to 100\%.}
    \label{fig:drug_classes}
\end{figure}

\paragraph{Treatment recommendation heterogeneity} Figure~\ref{fig:treatment_diversity} presents the number of distinct treatment regimens recommended across patients at each decision stage, for each regression approach and reward specification. For each reward specification and decision stage, both OLS and linear SVR recommended a single treatment regimen across all patients, indicating no patient-specific variation in recommendations. However, the recommended regimen varied across decision stages and was not necessarily the same between OLS and linear SVR. That is, the treatment policies estimated using OLS and linear SVR did not suggest a need to tailor treatment recommendations to individual patient characteristics. In contrast, RF produced heterogeneous treatment recommendations across patients, with between 17 and 28 distinct regimens recommended at a given stage. The number of distinct recommendations varied across decision stages and reward specifications, without a consistent temporal pattern across the four clinical objectives. To further characterize the recommendations obtained with RF, we examined the pharmacological classes included in the recommended treatment regimens (Figure~\ref{fig:drug_classes}). Thiazide diuretics were frequently represented across all reward specifications, appearing in 63\% to 95\% of recommendations on average across decision stages. However, the composition of recommended regimens varied according to the reward specification. Under the SBP reduction reward, CCBs and thiazide diuretics were the most frequently represented classes (84\% and 75\%, respectively). Under the negative SBP reward, thiazides (92\%) and ACEis (65\%) were most frequent. For the 120 mmHg target, thiazides (95\%) and CCBs (73\%) predominated, compared with CCBs (65\%) and thiazides (63\%) for the 130 mmHg target. These findings illustrate differences in the composition of RF treatment recommendations across clinical objectives. From a clinical perspective, the relatively infrequent selection
of potassium-sparing diuretics across reward specifications is
consistent with their generally modest blood pressure-lowering
effects and our clinical expectations. Indeed, these agents were
less frequently selected under the 120 mmHg SBP target than
under the 130 mmHg target. However, potassium-sparing diuretics
may serve important therapeutic roles in managing heart failure
or chronic kidney disease in selected patients, or in mitigating
potassium loss associated with other diuretics, particularly
thiazides. These additional therapeutic benefits were not
explicitly captured by the reward functions considered in
this study. A more detailed, stage-specific description is provided in Appendix~\ref{app:qlearning_results}. These first results highlight two distinct aspects of treatment recommendation heterogeneity: the ability of the regression approach to produce patient-specific recommendations and the influence of the reward specification on the composition of recommended treatment regimens.

\paragraph{Predictive performance}
As shown in Table~\ref{tab:qlearning_prediction}, the three regression approaches achieved similar predictive performance. OLS yielded the lowest RMSE (13.70 mmHg), followed by linear SVR (13.79 mmHg) and RF (13.88 mmHg). In contrast, linear SVR achieved the lowest MAE (10.37 mmHg), followed by RF (10.41 mmHg) and OLS (10.45 mmHg). Mean prediction errors were close to zero for OLS (0.01 mmHg) and RF (0.08 mmHg), compared with $-1.00$ mmHg for linear SVR. Overall, predictive performance differed only slightly across approaches, despite substantial differences in the heterogeneity of their treatment recommendations.

\begin{table}[ht]
\centering
\caption{Five-fold cross-validated prediction errors for
SBP reduction between months 9 and 12, corresponding to
the final treatment decision (stage 5).}
\label{tab:qlearning_prediction}
\begin{tabular}{lrrr}
\toprule
\textbf{Model} & \textbf{RMSE} & \textbf{MAE} & \textbf{Mean error} \\
\midrule
OLS        & 13.70 & 10.45 &  0.01 \\
Linear SVR & 13.79 & 10.37 & -1.00 \\
RF         & 13.88 & 10.41 &  0.08 \\
\bottomrule
\end{tabular}
\end{table}

\subsection{Conclusions from the illustrative analyses}

The two applications provide complementary insights into
the analysis of longitudinal antihypertensive treatment
data. The GEE analysis illustrates how reconstructed
treatment histories can be summarized through cumulative
exposure measures and related to repeated systolic blood
pressure measurements. The Q-learning analysis, in turn,
illustrates how longitudinal treatment and clinical
histories can be used to estimate sequential treatment
recommendations under different clinical objectives.

In the GEE application, all estimated associations
between cumulative treatment exposure, both its linear and quadratic terms, and systolic
blood pressure were statistically significant. The association between the number of distinct drug classes prescribed and SBP seemed to be stronger than for the other exposure cumulating treatment changes over time. This suggests that,
within the SPRINT data, pharmacological diversity and
the frequency of treatment modifications capture
different aspects of antihypertensive treatment
histories, with distinct patterns of association
with blood pressure. The magnitude of these associations
also varied across working correlation structures,
highlighting the importance of model specification
when analyzing longitudinal treatment exposures.

In the Q-learning application, the three regression
approaches achieved similar predictive performance,
with OLS yielding the lowest RMSE and linear SVR the
lowest MAE, without a single approach consistently
outperforming the others. However, RF
produced more heterogeneous treatment recommendations
across patients and decision stages, with their
pharmacological composition varying according to
the reward specification. Applied to SPRINT, these
results illustrate how patient histories can be used
to estimate dynamic treatment regimes that account
for heterogeneity across patients and evolving clinical
objectives. In particular, RF demonstrated
greater flexibility in translating this heterogeneity
into stage-specific treatment decisions.

Taken together, these analyses demonstrate the
potential of publicly available clinical trial data
to support a broad range of statistical investigations
when accompanied by appropriate longitudinal data
preparation. By reconstructing patient histories,
harmonizing treatment information, and organizing
repeated clinical measurements into a consistent
structure, the proposed workflow enables applications
ranging from population-averaged regression to
individualized sequential decision-making. Beyond
the specific findings of either illustration, the
main contribution lies in providing a reproducible
foundation through which publicly available clinical
data can be more readily used to develop, implement,
and evaluate statistical methodologies.

\section{Discussion}

The present work demonstrates how publicly available clinical trial data can be transformed into a structured and reproducible longitudinal dataset suitable for a range of statistical analyses, with particular attention to the requirements of longitudinal (including DTR) estimation. Using SPRINT as a case study, we developed a workflow that integrates information distributed across heterogeneous data sources, reconstructs patient histories over standardized follow-up visits, harmonizes antihypertensive treatments, and addresses missing covariate information. A central contribution of this work is the documentation of preprocessing decisions that are often treated as preliminary technical steps, despite their importance for subsequent statistical analyses. By making these decisions explicit and providing the corresponding R code, the proposed framework facilitates reproducibility and provides a practical starting point for researchers seeking to apply longitudinal methods to SPRINT or similarly structured clinical trial databases.

In developing this workflow, several methodological choices were made that deserve consideration. First, the selection of covariates was guided by their clinical relevance and availability across the SPRINT data sources, rather than aiming to include all recorded variables. Missing covariate information was handled using MICE, while treatment assignments and outcomes were left unimputed. Unlike covariate imputation, imputing missing treatment information or entire visits would require additional assumptions about treatment decisions, their timing, and the evolution of patient characteristics between observations. We therefore restricted the analysis to patients with sufficient observed information to reconstruct their treatment trajectories. Second, we focused on the first year after randomization, constructing trajectories across seven standardized visits. Extending the analysis to later follow-up periods would introduce additional challenges related to missing visits and longer treatment histories. Finally, representing medications through pharmacological classes reduced the treatment space, making it more manageable for statistical analyses, particularly sequential treatment methods such as Q-learning, at the expense of prescription-level detail. Overall, these choices reflect trade-offs between data completeness, clinical interpretability, and analytical feasibility.

Among these preparation steps, medication harmonization warranted particular attention, motivating our comparison of LLM-generated and expert-guided approaches. This comparison highlights both the potential and the limitations of generative AI for preparing clinical data. Without access to expert-derived mappings or classification rules, the independently generated LLM workflow classified a substantial proportion of raw medication names and achieved 97.0\% agreement among entries classified by both approaches. Interestingly, the procedure proposed by the LLM reproduced several key steps of the established expert-guided approach, including the standardization of medication names, identification of active ingredients, and assignment of pharmacological classes. This suggests that LLMs can provide a useful starting point for medication harmonization, particularly by performing much of the initial processing, which can subsequently be refined and validated through expert review.

The LLM-assisted workflow required substantially less manual
intervention than the expert-guided procedure, although it
achieved lower classification coverage. Disagreements were
primarily associated with combination medications, particularly
when an active ingredient was omitted, potentially affecting
the reconstruction of longitudinal treatment histories.

Although the LLM-based workflow was conducted in a private browsing session without access to previous conversations or expert-derived mappings, these precautions cannot establish complete independence from the model's pre-existing knowledge or rule out potential platform-level influences. Consequently, while the similarity between the LLM-generated procedure and the established expert-guided approach is encouraging, the extent to which it reflects knowledge acquired during model training cannot be determined. A systematic comparison of LLMs and prompting strategies, including iterative refinement, was beyond the scope of this study but represents an interesting avenue for future work. The LLM-assisted workflow may therefore offer a practical means of obtaining an initial medication harmonization within a relatively short time frame, particularly in methodological studies where clinical data are primarily used to illustrate statistical approaches. However, subject-matter expertise remains important for reviewing and validating the resulting classifications.

The GEE and Q-learning applications provided realistic examples of analyses that can be conducted using the proposed SPRINT longitudinal dataset. The GEE analysis investigated the assocation between SBP and different cumulative exposures, the definitions of which were allowed by the longitudinal structure of the data. The GEE analysis was used for illustrative purpose and the results, point estimates and confidence intervals, should be interpreted with care. In particular, the associations cannot be interpreted as causal effects. Similarly, although the Q-learning application illustrates the estimation of DTRs using the reconstructed SPRINT data, the resulting treatment recommendations should not be interpreted as clinically validated strategies. Importantly, although SPRINT was a randomized clinical trial, randomization concerned treatment strategies rather than individual antihypertensive medications. Consequently, causal interpretation of the estimated drug-specific treatment policies relies on additional assumptions, including the absence of unmeasured confounding in medication assignment conditional on the observed patient history. Further evaluation would therefore be required before considering these estimated policies for clinical decision-making. The differences between regression approaches
also illustrate a broader trade-off between model flexibility
and interpretability in DTR estimation. Compared with OLS
and linear SVR, RF can capture more complex
relationships between patient characteristics, treatment
histories, and outcomes, allowing for greater heterogeneity
in the estimated treatment policies. However, increased model complexity may come at the expense
of interpretability and statistical precision, potentially
leading to less stable treatment recommendations,
particularly in settings with limited sample sizes. The choice of regression method should therefore
consider not only predictive performance and the ability
to capture patient heterogeneity, but also the
interpretability of the resulting DTR.

Overall, the proposed workflow provides a reproducible
foundation for a wide range of statistical investigations
using the SPRINT data. The general approach, including
LLM-assisted medication harmonization, could also be
adapted to other clinical datasets containing free-text
medication information.

\backmatter

\section*{Acknowledgments}

Erica E. M. Moodie is a Canada Research Chair (Tier 1) in Statistical Methods for Precision Medicine, funded by the Canadian Institutes of Health Research (CIHR). This work was supported by a Natural Sciences and Engineering Research Council of Canada (NSERC) Discovery Grant, with computational resources provided by the Digital Research Alliance of Canada. The authors thank the National Institutes of Health (NIH) and BioLINCC for access to the SPRINT data.

% arXiv: bibliography generated with the original Springer Nature BibTeX style.

\begin{appendices}

\renewcommand{\thetable}{\Alph{section}\arabic{table}}
\renewcommand{\theHtable}{appendix.\Alph{section}.\arabic{table}}
\makeatletter
\@addtoreset{table}{section}
\makeatother

\section{Additional Data Preparation Details}
\label{app:data_preparation}

\begin{table}[ht]
\centering
\footnotesize
\caption{Time-fixed baseline covariates retained for the longitudinal analytic dataset.}
\label{tab:baseline_covariates_annexe}
\begin{tabularx}{\textwidth}{l l X X}
\hline
\textbf{Variable} &
\textbf{Source table} &
\textbf{Description and specific preparation} &
\textbf{Variable encoding} \\
\hline

RZ\_AGE &
keyvar &
Participant age at randomization &
Continuous \\

CVDHISTORY &
keyvar &
Has clinical or subclinical cardiovascular disease at baseline &
Binary \\

RACE &
incl\_excl &
Participant race/ethnicity. Concatenation of the five RACE\_* variables and OTHER. &
Categorical (WHITE, BLACK, INDIAN, HAWAIIAN, ASIAN, OTHER) \\

GENDER &
incl\_excl &
Participant sex  &
Binary (Male/Female) \\

SMOKED100 &
bl\_history &
Have you smoked at least 100 cigarettes in your lifetime? &
Categorical (Yes, No, Don't Know, Refuse to Answer) \\

DIABETES &
bl\_history &
Have you ever been told by a physician that you have diabetes or high blood sugar? &
Binary \\

ASPIRIN &
bl\_history &
Do you use aspirin on a daily basis? &
Binary \\

WEIGHT &
bl\_meds\_physexam &
Participant weight in pounds &
Continuous \\

HEIGHT &
bl\_meds\_physexam &
Participant height in inches &
Continuous \\

STATINE &
bl\_meds\_physexam &
Derived from baseline RX medication variables. Indicator equal to 1 if a statin was recorded in at least one medication field. &
Binary \\

\hline
\end{tabularx}

\end{table}

\begin{table}[ht]
\centering
\caption{Time-varying covariates used to construct the longitudinal patient histories.}
\label{tab:time_varying_covariates}
\footnotesize
\begin{tabularx}{\textwidth}{l X X X}
\hline
\textbf{Variable} &
\textbf{Source table} &
\textbf{Description and specific preparation} &
\textbf{Variable encoding} \\
\hline

FORMDAYS &
All longitudinal tables &
Days since randomization at the time of the visit &
Continuous \\

SEATSYS &
intbp\_1m, intbp\_2m, intbp\_6m, stbp\_anfu, stbp\_nanfu &
Average of three seated systolic blood pressure measurements &
Continuous \\

SEATDIAST &
intbp\_1m, intbp\_2m, intbp\_6m, stbp\_anfu, stbp\_nanfu &
Average of three seated diastolic blood pressure measurements &
Continuous \\

SEATHEART &
intbp\_1m, intbp\_2m, intbp\_6m, stbp\_anfu, stbp\_nanfu &
Average of three seated heart rate measurements &
Continuous \\

\hline
\end{tabularx}

\end{table}

\begin{table}[htbp]
\centering
\caption{Missing data by variable and scheduled visit
before cohort selection and multiple imputation.}
\label{tab:missing_data_appendix}

\footnotesize
\setlength{\tabcolsep}{4pt}
\renewcommand{\arraystretch}{1.3}

% Two-line cells: count and percentage
\newcommand{\miss}[2]{%
  \begin{tabular}{@{}c@{}}
  #1\\[-1pt]
  {\scriptsize (#2)}
  \end{tabular}%
}

\begin{tabular*}{\textwidth}{@{\extracolsep{\fill}}lccccccc@{}}
\toprule
\textbf{Variable} &
\textbf{0M} & \textbf{1M} & \textbf{2M} &
\textbf{3M} & \textbf{6M} & \textbf{9M} &
\textbf{12M} \\
\midrule

Age & \miss{0}{0.0\%} & -- & -- & -- & -- & -- & -- \\
Gender & \miss{0}{0.0\%} & -- & -- & -- & -- & -- & -- \\
Race & \miss{2}{0.0\%} & -- & -- & -- & -- & -- & -- \\
Cardiovascular disease history
& \miss{0}{0.0\%} & -- & -- & -- & -- & -- & -- \\
Smoking history & \miss{24}{0.3\%} & -- & -- & -- & -- & -- & -- \\
Diabetes & \miss{16}{0.2\%} & -- & -- & -- & -- & -- & -- \\
Aspirin use & \miss{33}{0.4\%} & -- & -- & -- & -- & -- & -- \\
Statin use & \miss{2715}{29.0\%} & -- & -- & -- & -- & -- & -- \\
HDL cholesterol & \miss{327}{3.5\%} & -- & -- & -- & -- & -- & -- \\
Height & \miss{2753}{29.4\%} & -- & -- & -- & -- & -- & -- \\
Weight & \miss{2745}{29.3\%} & -- & -- & -- & -- & -- & -- \\

\midrule

Systolic blood pressure
& \miss{15}{0.2\%}
& \miss{346}{3.7\%}
& \miss{592}{6.3\%}
& \miss{442}{4.7\%}
& \miss{643}{6.9\%}
& \miss{846}{9.0\%}
& \miss{907}{9.7\%} \\

Diastolic blood pressure
& \miss{15}{0.2\%}
& \miss{346}{3.7\%}
& \miss{592}{6.3\%}
& \miss{442}{4.7\%}
& \miss{643}{6.9\%}
& \miss{846}{9.0\%}
& \miss{907}{9.7\%} \\

Heart rate
& \miss{17}{0.2\%}
& \miss{347}{3.7\%}
& \miss{592}{6.3\%}
& \miss{444}{4.7\%}
& \miss{643}{6.9\%}
& \miss{848}{9.1\%}
& \miss{909}{9.7\%} \\

\midrule

Treatment at each visit
& \miss{19}{0.2\%}
& \miss{323}{3.5\%}
& \miss{548}{5.9\%}
& \miss{406}{4.3\%}
& \miss{583}{6.2\%}
& \miss{734}{7.8\%}
& \miss{843}{9.0\%} \\

\bottomrule
\end{tabular*}

\vspace{2mm}

\begin{minipage}{\textwidth}
\footnotesize
\textit{Note:}
Values are $n$ (\%) among all randomized participants
($N=9,361$), before selection of the analytic cohort
($N=7,704$). Missingness includes absent visit records.
Baseline covariates were measured once; clinical
measurements and treatments were recorded longitudinally.
Dashes indicate variables measured only at baseline.
\end{minipage}

\end{table}

\clearpage

\section{ChatGPT-Assisted Data Cleaning}
\label{app:llm_prompts}

\subsection*{Prompts and Generated Responses}

\begin{tcolorbox}[
    enhanced,
    colback=VeryLightGray,
    colframe=PromptBlue!60,
    boxrule=0.6pt,
    arc=2mm,
    left=5mm,
    right=5mm,
    top=4mm,
    bottom=4mm
]

\begin{tabular}{@{}ll@{}}
\textbf{AI system:} & ChatGPT (OpenAI) \\[2mm]
\textbf{Model:} & GPT-5.6 Sol \\[2mm]
\textbf{Date of interaction:} & October 7, 2026 \\[2mm]
\textbf{Application:} &
Cleaning and harmonization of medication data \\
& from the SPRINT clinical trial dataset
\end{tabular}

\end{tcolorbox}

\medskip

\textit{
This appendix documents the interactions with ChatGPT used during the
medication data-cleaning process. User prompts and ChatGPT-generated responses
are reported separately and in chronological order. The prompts and responses
are reproduced as submitted and generated, respectively. The raw data supplied
to ChatGPT are not reproduced in this appendix, as they are available in the
accompanying GitHub repository. Similarly, the final R script generated during
the interaction is not reproduced here and is provided in the repository.
}

% ============================================================
% INTERACTION 1
% ============================================================

\stepcounter{interaction}

\begin{promptbox}

Here are raw data extracted from a clinical trial dataset. Could you help me
clean this column for statistical analysis using a reproducible R script?

\medskip

\textit{[The data provided with this prompt are omitted here and are available
in the accompanying GitHub repository.]}

\end{promptbox}

\begin{responsebox}

Yes. The safest approach is to \textbf{preserve the raw column unchanged}
and create a normalized medication variable using deterministic rules, while
separately flagging combinations and ambiguous/non-antihypertensive entries.

I'd recommend a script that:

\begin{itemize}
    \item normalizes case, whitespace, punctuation, and common OCR/typing errors;
    \item removes dose/timing/instruction text;
    \item maps brand names to generic names;
    \item distinguishes combination products such as \texttt{lisinopril/HCTZ};
    \item preserves clinically meaningful formulation distinctions such as
    \textbf{metoprolol succinate vs tartrate};
    \item identifies potassium supplements and non-antihypertensive medications
    rather than silently dropping them;
    \item produces an audit table showing
    \textbf{raw value $\rightarrow$ cleaned value $\rightarrow$ rule used};
    \item avoids fuzzy matching that could incorrectly convert unrelated drugs
    into antihypertensives;
    \item makes the mapping dictionary editable and version-controllable.
\end{itemize}

For a dataset this messy, I would \textbf{not} try to solve everything with
one giant regex or fuzzy-matching threshold. A curated synonym dictionary
plus conservative preprocessing is much more reproducible.

\end{responsebox}

% ============================================================
% INTERACTION 2
% ============================================================

\stepcounter{interaction}

\begin{promptbox}

This approach sounds appropriate. Could you now apply it to this data I
provided and give me the complete reproducible R script for cleaning this
column?

\end{promptbox}

\begin{responsebox}

Absolutely. I'll make the script self-contained: it will accept your raw
\texttt{MEDNAME\_RAW} column, standardize the obvious spelling/formatting
variants, map brand names and combinations to canonical generic names, retain
dose/formulation information where clinically meaningful, and produce an
audit trail plus QA summaries.

One important design choice: \textbf{the script will never silently discard
an unmapped value}. Anything it cannot confidently classify becomes
\texttt{UNMAPPED}, with the original value preserved for review.

\end{responsebox}

% ============================================================
% INTERACTION 3
% ============================================================

\stepcounter{interaction}

\begin{promptbox}

Yes, please proceed and provide the complete R script.

\end{promptbox}

\begin{responsebox}

Below is a self-contained R script designed for your
\texttt{MEDNAME\_RAW} column. It is deliberately conservative: spelling
variants are normalized, medication instructions are stripped for
classification, combination drugs are retained as combinations, and anything
uncertain is sent to an audit table rather than being guessed.

\medskip

\begin{center}
\textit{[The complete R script generated at this point in the response is
omitted here and is available in the accompanying GitHub repository.]}
\end{center}

\medskip

\textbf{A couple of important points about this implementation}

There are \textbf{two levels of cleaning} in the script:

\begin{enumerate}
    \item \textbf{Medication-level normalization}

    For example, variants such as \texttt{Norvasc}, \texttt{NORVASC},
    \texttt{amlodipine}, \texttt{Amlodipine Besylate}, and numerous obvious
    misspellings are brought toward the same canonical medication.

    \item \textbf{Therapeutic-class normalization}

    The resulting medication is also assigned to a class such as
    \texttt{ACE\_inhibitor}, \texttt{ARB}, \texttt{beta\_blocker},
    \texttt{calcium\_channel\_blocker}, \texttt{thiazide\_diuretic}, etc.
\end{enumerate}

The raw value is always retained, so you can trace something like:

\begin{center}
\ttfamily
MEDNAME\_RAW\\
$\downarrow$\\
med\_normalized\\
$\downarrow$\\
med\_for\_mapping\\
$\downarrow$\\
medication\_clean\\
$\downarrow$\\
medication\_class
\end{center}

\medskip

\textbf{One methodological caution}

I would \textbf{not yet treat this script as a final validated medication
ontology} for publication without reviewing
\texttt{unmapped\_medications.csv} and, ideally, the full
\texttt{medication\_audit.csv}.

Your source column contains some particularly tricky cases, for example:

\begin{itemize}
    \item \texttt{metoprolol} without specifying succinate vs tartrate;
    \item combination products with incomplete names;
    \item entries such as \texttt{HCTZ}, where the exact formulation isn't
    necessarily known;
    \item \texttt{atenolol (norvasc)}, which may represent a data-entry
    artifact rather than a true combination;
    \item \texttt{Flomax}, \texttt{tamsulosin}, potassium, aspirin, warfarin,
    etc., which are present but aren't antihypertensives;
    \item entries containing instructions such as ``hold for SBP $<110$''
    or ``PRN SBP $>160$'';
    \item possible transcription errors that could theoretically correspond
    to more than one drug.
\end{itemize}

For statistical analysis, \textbf{those distinctions matter}. In particular,
I would keep \texttt{medication\_clean} and \texttt{medication\_class}
separate rather than collapsing everything immediately to
``antihypertensive: yes/no.''

Also, there is an important issue in the supplied data: some entries appear
to represent \textbf{combination products and their individual components
separately}, so simply counting unique strings would substantially
overestimate the number of distinct medications.

The audit files produced by the script are therefore part of the cleaning
methodology, not merely diagnostic extras.

\end{responsebox}

% ============================================================
% INTERACTION 4
% ============================================================

\stepcounter{interaction}

\begin{promptbox}

I tried to run the script exactly as provided and obtained the following error:

\begin{verbatim}
Error in
source("scripts/05_ChatGPT_script_treatment.R")
: scripts/05_ChatGPT_script_treatment.R:194:5:
unexpected symbol
\end{verbatim}

Could you identify the issue and provide the necessary correction?

\end{promptbox}

\begin{responsebox}

Yes. The error means R encountered a token at \textbf{line 194, column 5}
that cannot legally appear where it occurs. In practice, this is usually
caused by a missing \texttt{)}, \texttt{\}}, comma, or quote on line 194
\textbf{or, more often, on one of the preceding lines}.

I don't currently have the contents of the script you ran in the visible
conversation, so I can't reliably identify the exact offending character
without seeing that portion of the file.

Please paste \textbf{lines 180--200} of
\texttt{05\_ChatGPT\_script\_treatment.R} (or the complete script), and I'll
identify the exact syntax error and return the corrected section.

\end{responsebox}

\medskip

\textit{The interactions reproduced above conclude at the beginning of the code-debugging process. Subsequent exchanges focused exclusively on correcting programming errors to ensure that the generated R script could be executed. As these exchanges did not involve further medication harmonization or classification decisions, they are not included in this appendix.}

% ============================================================
% APPENDIX C: ADDITIONAL Q-LEARNING RESULTS
% ============================================================

\clearpage

% ============================================================
% ADDITIONAL Q-LEARNING RESULTS
% ============================================================

\clearpage

\section{Terminology and Representation of Antihypertensive Treatments}
\label{app:treatment_terminology}

To support and clarify the understanding of the treatment
data processing and harmonization procedures,
Tables~\ref{tab:treatment_terminology} and
\ref{tab:treatment_classification} provide the key
terminology and classification definitions used throughout
this study.

% ============================================================
% TABLE 1: TREATMENT TERMINOLOGY
% ============================================================

\begin{table}[htbp]
\centering
\footnotesize
\caption{Terminology used for medication harmonization and
longitudinal treatment representation.}
\label{tab:treatment_terminology}

\begin{tabularx}{\textwidth}{@{}p{0.27\textwidth}X p{0.25\textwidth}@{}}
\toprule
\textbf{Term} &
\textbf{Definition} &
\textbf{Example} \\
\midrule

Raw medication name &
Original medication-name entry recorded in the SPRINT
database, before cleaning or harmonization. Entries may
include generic or brand names, abbreviations, spelling
variants, and typographical errors. &
\texttt{NORVASC};
\texttt{HCTZ};
\texttt{amlodipine}. \\

\addlinespace

Standardized active ingredient(s) &
Harmonized representation of the active ingredient(s)
identified from a raw medication name, accounting for
brand names, generic names, abbreviations, spelling
variants, and combination products. &
\texttt{amlodipine};
\texttt{hydrochlorothiazide}. \\

\addlinespace

Observed treatment regimen &
Set of medications recorded for a patient at a given
visit, before medication harmonization and
pharmacological classification. &
NORVASC + HCTZ. \\

\addlinespace

Class-based treatment regimen &
Combination of pharmacological classes representing
the medications recorded for a patient at a given visit,
after harmonization and classification according to
the expert-defined nomenclature. &
CCB + Thiazide. \\

\addlinespace

Predicted treatment regimen &
Combination of pharmacological classes recommended
for a patient at a given decision stage by an estimated
treatment decision rule, based on the patient's
observed clinical history. &
\makecell[l]{
$\hat{\pi}_t(H_{it}) =$ \\
$\text{CCB + Thiazide}$.
} \\

\bottomrule
\end{tabularx}

\vspace{0.3em}
\begin{minipage}{\textwidth}
\footnotesize
\textit{Note:} CCB: calcium channel blocker;
HCTZ: hydrochlorothiazide.
\end{minipage}

\end{table}

% ============================================================
% TABLE 2: PHARMACOLOGICAL CLASSIFICATIONS
% ============================================================

\begin{table}[htbp]
\centering
\footnotesize
\caption{Pharmacological classification systems used
in the expert-guided and LLM-generated procedures.}
\label{tab:treatment_classification}

\begin{tabularx}{\textwidth}{@{}p{0.21\textwidth}X p{0.43\textwidth}@{}}
\toprule
\textbf{Classification} &
\textbf{Description} &
\textbf{Classification categories} \\
\midrule

Expert-defined classification &
Classification based on 11 fundamental pharmacological
classes, resulting in 29 distinct classification categories
representing individual classes or combinations of classes. &
Angiotensin-converting enzyme inhibitors (ACEi),
angiotensin receptor blockers (ARB),
calcium channel blockers (CCB),
beta blockers,
thiazide diuretics,
loop diuretics,
potassium-sparing diuretics,
alpha blockers,
centrally acting antihypertensive agents,
vasodilators, and
direct renin inhibitors. \\

\addlinespace

LLM-generated classification:
Applied &
Of the 33 predefined classification labels,
32 were observed in the SPRINT data:
14 individual antihypertensive classes,
9 combinations of antihypertensive classes,
and 9 other medication categories. &
\textit{Individual antihypertensive classes:}
ACE inhibitors,
ARBs,
calcium channel blockers,
beta blockers,
thiazide diuretics,
thiazide-like diuretics,
loop diuretics,
potassium-sparing diuretics,
aldosterone antagonists,
alpha-1 blockers,
central alpha-2 agonists,
central sympatholytics,
direct vasodilators,
direct renin inhibitors.

\medskip
\textit{Combinations:}
ACEi + Thiazide,
ARB + Thiazide,
ARB + Thiazide-like,
Beta blocker + Thiazide,
Potassium-sparing diuretic + Thiazide,
Aldosterone antagonist + Thiazide,
CCB + ARB,
CCB + ACEi,
Renin inhibitor + ARB.

\medskip
\textit{Other medication categories:}
Nitrates,
cardiac glycosides,
antiarrhythmics,
electrolyte supplements,
urinary alpha-1 blockers,
5-alpha-reductase inhibitors,
anticoagulants,
antiplatelet agents,
and other medications. \\

\addlinespace

LLM-generated classification:
Not applied &
One predefined classification label was not observed
in the SPRINT data. &
Phosphodiesterase-5 inhibitors (PDE5 inhibitors). \\

\bottomrule
\end{tabularx}
\end{table}

\begin{table}[htbp]
\centering
\footnotesize
\caption{Correspondence between LLM-generated and
expert-defined pharmacological classifications.}
\label{tab:classification_crosswalk}

\begin{tabularx}{\textwidth}{@{}XX@{}}
\toprule
\textbf{LLM-generated label} &
\textbf{Expert-defined classification} \\
\midrule
\texttt{ACE\_inhibitor} & ACEi \\
\texttt{ARB} & ARB \\
\texttt{ARB\_thiazide} & ARB + Thiazide \\
\texttt{aldosterone\_antagonist} & PotassiumSparing \\
\texttt{alpha1\_blocker} & AlphaBlocker \\
\texttt{beta\_blocker} & BetaBlocker \\
\texttt{calcium\_channel\_blocker} & CCB \\
\texttt{calcium\_channel\_blocker\_ARB} & ARB + CCB \\
\texttt{potassium\_sparing\_diuretic} & PotassiumSparing \\
\texttt{potassium\_sparing\_diuretic\_thiazide}
& PotassiumSparing + Thiazide \\
\texttt{thiazide\_diuretic} & Thiazide \\
\texttt{thiazide\_like\_diuretic} & Thiazide \\
\bottomrule
\end{tabularx}
\end{table}

\clearpage

\section{Additional Q-learning Results}
\label{app:qlearning_results}

\subsection*{Backward Q-learning algorithm}

Algorithm~\ref{alg:BQ} presents the backward Q-learning
procedure for estimating Q-functions over a finite
sequence of decision stages, using intermediate rewards
observed at each stage. These rewards are incorporated
into the backward recursion through the construction
of pseudo-outcomes.

\begin{algorithm}[ht]
\caption{Backward Q-learning}
\label{alg:BQ}

\begin{algorithmic}[1]

\Statex \textbf{Input}
\State Offline training data consisting of admissible
histories $H_t$, treatments $A_t$, and rewards $Y_t$
for $t=0,\dots,T$, and a fitting algorithm
(parametric or non-parametric).

\Statex \textbf{Final stage $T$}

\State Estimate $Q_T$ from $(Y_T,H_T,A_T)$ such that
\[
\hat{Q}_T(h_T,a_T)
\triangleq
\widehat{\mathbb{E}}\left(
Y_T \mid H_T=h_T,A_T=a_T
\right).
\]

\For{$t=T-1,\dots,0$}

    \State Compute the pseudo-outcome
    \[
    \tilde{Y}_t
    =
    Y_t+
    \max_{a_{t+1}\in\mathcal A_{t+1}}
    \hat{Q}_{t+1}(H_{t+1},a_{t+1}).
    \]

    \State Estimate
    \[
    \hat{Q}_t(h_t,a_t)
    \triangleq
    \widehat{\mathbb{E}}\left(
    \tilde{Y}_t
    \mid H_t=h_t,A_t=a_t
    \right).
    \]

\EndFor

\Statex \textbf{Output}

\State The estimated optimal policies
$\{\hat{\pi}^{\star}_0,\dots,\hat{\pi}^{\star}_T\}$,
where
\[
\hat{\pi}^{\star}_t(h_t)
=
\arg\max_{a_t\in\mathcal A_t}
\hat Q_t(h_t,a_t).
\]

\end{algorithmic}
\end{algorithm}

In the SPRINT analyses, we considered six treatment decision stages ($t=0,\ldots,5$), with the final decision occurring at month 9. The stage-specific rewards were defined according to the four specifications presented in Table~\ref{tab:reward_functions} of the main paper. For the backward Q-learning recursion, the reward associated with decision stage $t$ was defined as $Y_t=R_{t+1}$, for $t=0,\ldots,5$, corresponding to the clinical outcome observed at the subsequent visit. Each Q-function was estimated using a pseudo-outcome incorporating both the observed reward associated with the current treatment decision and the estimated optimal value at the subsequent decision stage. The regression models used to estimate the Q-functions were ordinary least squares, linear support vector regression, and random forest.

\newpage

\subsection*{Stage-specific composition of treatment recommendations}

\begin{figure}[htbp]
    \centering
    \includegraphics[
        width=\textwidth,
        height=0.85\textheight,
        keepaspectratio
    ]{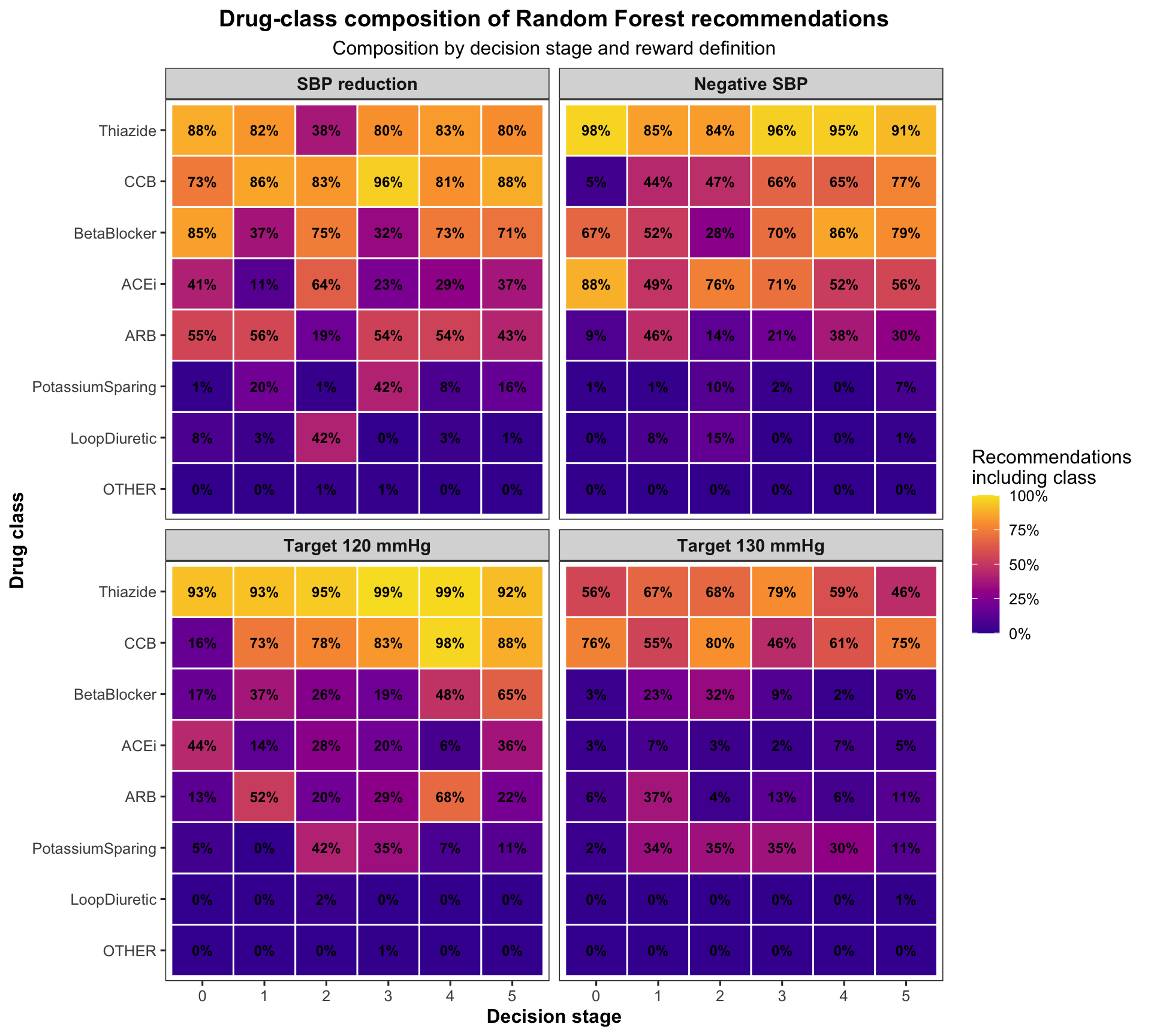}
    \caption{Stage-specific pharmacological composition
    of treatment regimens recommended by RF Q-learning
    under four reward specifications: SBP reduction,
    negative SBP, and SBP targets of 120 and 130 mmHg.
    Each cell represents the percentage of patients
    whose recommended treatment regimen includes the
    corresponding pharmacological class at a given
    decision stage. Classes absent from the recommended
    regimens at a given stage are assigned a proportion
    of zero. Percentages are rounded to the nearest
    integer. Because recommended regimens may contain
    multiple pharmacological classes, percentages
    within each stage do not sum to 100\%.}
    \label{fig:appendix_rf_composition}
\end{figure}

Figure~\ref{fig:appendix_rf_composition} presents
the stage-specific composition of treatment regimens
recommended by Random Forest (RF) Q-learning
under the four reward specifications.

While the main manuscript summarizes the average
representation of pharmacological classes across
decision stages, this figure provides a more detailed
description of how the composition of recommended
treatments varies over time.

\end{appendices}


\end{document}